\documentclass[aps,prd,preprint,eqsecnum,nofootinbib,showkeys,showpacs,groupedaddress,a4paper,byrevtex]{revtex4-1}
\usepackage{graphicx, subfigure}
\usepackage{amsthm,amssymb,amsmath,amsfonts,bm}

\makeatletter

\begin{document}
\vspace{-5cm}
\title{Bound states of three impenetrable particles in 1D
%with zero-range interactions
}
\author{O.~I.~Kartavtsev}\email{oik@jinr.ru}
\author{A.~V.~Malykh}\email{maw@theor.jinr.ru}
\affiliation{Joint Institute for Nuclear Research, Dubna, 141980, Russia} 
\date{\today}
\begin{abstract} 

Bound-state problem is considered for three impenetrable one-dimensional particles interacting 
via the simplified zero-range model described by the one-side boundary condition. 
The bound-state solutions turns out to be the diffraction-less, i.~e., a sum of plane waves 
(as in Bethe ansatz). 
The explicit dependence of the eigen-energies and wave functions are given as a function of 
the mass ratios and the interaction strengths. 
Relation to the exact solution of the diffraction problem for the impedance wedge is discussed. 

\end{abstract}
\maketitle

\section{Introduction}
\label{intro} 

Recent achievements in investigation of ultra-cold gases, inter alia, have revived 
significant interest to low-dimensional systems; see, for example, 
the reviews~\cite{Cazalilla11,Guan13,Sowinski19} on the one-dimensional problems. 
Besides the interest to specific 1D dynamics, consideration of 1D systems is useful 
for simplification of more elaborated problems. 

Another important point is to use the zero-range interaction 
model (ZRM), which is a good approximation for the low-energy processes in the case 
of short-range interactions, when the dependence on potential form disappears. 
A number of few-body 1D problems with interaction given by ZRM have been solved in 
the recent years~\cite{Kartavtsev09,Mehta15,Liu21,Tononi22}. {\small }
Even within the framework of ZRM, the three-body problem remains sufficiently complicated 
and further assumptions are needed to make calculations more simple and feasible. 
In particular, it was proposed~\cite{Nussenzveig61} to use the model of impenetrable 
one-dimensional particles, which interact by means of the one-side boundary condition, 
to deal the break-up process~\cite{Lieb59}. 

The three-body problem described within the framework of this model is mathematically 
equivalent to the diffraction of waves by an impedance wedge as considered  in~\cite{Malyuzhinets58,William59}. 
Using this model, it was possible to find the exact solution for diffraction 
on an impedance wedge by means of the Maluzhinetz-Sommerfeld 
transformation~\cite{Malyuzhinets58}. 
Furthermore, similar results were presented also for the three-body scattering 
problem~\cite{McGuire72,Lipszyc80}. 

In the present report, it is found that all the bound-state solutions are of the simple 
diffraction-less form, namely, are sums of the plane waves (usually known as Bethe ansatz). 
The spectrum of bound-state energies turns out to be the second order polynomial in two 
interaction strengths and the condition of arising the bound states is obtained. 
Thus, one obtains especially simple solution for the bound states of this analytically 
solvable model.

\section{Outline}

\subsection{Zero-range model for the impenetrable particles} 

One introduces the simplified zero-range model defined by the two-body boundary condition, 
which can be written as 
\begin{equation}
\label{bc2body}
\lim_{ z\rightarrow + 0} \left[\dfrac{d }{d z} + \lambda \sqrt{ 2 \mu } \right] \psi = 0 \ ,
\end{equation}
where $ z $ is an inter-particle distance, $ \mu $ is a reduced 
mass, $\lambda$ is an interaction strength. 
By definition for impenetrable particles, $ z \ge 0 $ takes non-negative values. 

There is the bound state in the two-body problem for $ \lambda > 0 $, which wave function 
is of the form $ \psi_{\mathrm{2b}} \sim e^{-z/a}$ and the binding energy 
$\epsilon_{\mathrm{2b}} = \lambda^2$, where $ a $ is the two-body scattering length 
$a = \dfrac{1}{\lambda \sqrt{2 \mu}} $. 
The zero-energy solution is written as $ \psi_{\mathrm{E = 0}} = z-a $. 

The zero-range interaction of this kind could be considered as the zero-range limit 
of the potential with infinite repulsive core for $ z \to 0 $ and the attractive well, 
which range shrink to zero in this limit, thus restricting the motion of particles 
to the half space $ z \ge 0 $. 

\subsection{Three-body problem}

Consider the system of three impenetrable particles and denote their masses 
by $ m_i $ and positions by $ z_i $. 
It is assumed that there is interaction of particles in the pairs $ 1 - 2 $ and $ 2 - 3 $ 
described by means of the boundary conditions in the form~(\ref{bc2body}), which 
strengths are $ \lambda_1 $ and $ \lambda_2 $ , respectively. 

Introducing two sets of the scaled Jacobi variables $\{ x_i, y_i \} $ defined as 
$x_i = \sqrt{2 \mu_i} \left( z_{i + 1} - z_i \right) $ and $ y_i = \sqrt{2 \tilde \mu_i}
\left( {z}_j - \dfrac{ m_i z_i + m_{i + 1} z_{i + 1} }{ m_i + m_{i + 1}} \right) $ 
(for $ i = 1, 2 $ and $ j\neq i,i + 1 $), where the reduced masses are given by 
$ \mu_i = \dfrac{m_i m_{i + 1}}{m_i + m_{i + 1}} $ and 
$ \tilde{\mu}_i = \dfrac{m_j(m_i + m_{i + 1})}{m_1 + m_2 + m_3}$, 
one finds that in the center-of-mass frame the wave function $ \Psi $ 
satisfies the Helmholtz equation and the boundary conditions of the form~(\ref{bc2body}), 
\begin{subequations}
	\label{initial_system}
	\begin{equation}
		\left[\dfrac{\partial^2}{\partial x_i^2} +
		\dfrac{\partial^2}{\partial y_i^2} 
		- \varkappa^2\right] \Psi = 0,
	\end{equation}
	\begin{equation}
		\displaystyle
		\lim_{x_i\rightarrow +0} \left[\dfrac{\partial }{\partial x_i} 
		+ \lambda_i\right] \Psi = 0\, \quad i = 1, 2 \ .
	\end{equation}
\end{subequations}
Here and below the units $ \hbar = 1 $ will be used. 
The wave number $ \varkappa $ is defined via relation to the three-body bound-state energy, 
$ E = - \varkappa^2 $. 
It is convenient to introduce the notation $ \lambda_i = \varkappa\sin\gamma_i$ for the interaction strengths $\lambda_i$ via $ \gamma_i $ corresponding to the {\em Brewster } angle in diffraction theory.

Two sets of Jacobi variables are connected by 
$ x_2 = -x_1 \sin\theta + y_1 \cos\theta $ and $ y_2 = -x_1 \cos\theta - y_1 \sin\theta $, 
where the kinematic angle $ \theta $ is given by 
\begin{equation} 
\label{theta}
\cos^2\theta = \dfrac{m_1 m_3}{(m_1 + m_2)(m_2 + m_3)}. 
\end{equation}
One should note that there are two different configurations for three impenetrable particles, 
namely $ z_1 < z_2 < z_3 $ and $ z_2 < z_1, z_3 $. 
Two signs of $ \cos\theta $ corresponds to different configurations: 
positive ($0 \le \theta \le \pi/2 $) for $ z_1 \le z_2 \le z_3 $ and negative for $ z_2 < z_1, z_3 $ 
($\pi/2 \le \theta \le \pi $). 
The kinematic angle $ \theta $ and two interaction strength defined by $ \gamma_i $ represent 
a complete set of parameters for the problem under consideration. 
It is clear that different sets of masses correspond to the same $ \theta $, therefore, 
to the same problem. 
Explicitly, one can write $ m_{1, 3} $ for given $ \theta $ as 
\begin{equation}
m_{1, 3} = \dfrac{m_2 (m_{3, 1} + m_2)\cos^2 \theta }{m_{3, 1} - (m_{3, 1} + m_2)\cos^2\theta}
\end{equation}
and, therefore, the same result of three-body calculation. 
In particular, some values of $ \theta $ correspond to the symmetric configurations, 
for example, if $ \theta = \pi/3 $ then $ m_{1, 3} = \dfrac{m_2 (m_{3, 1} + m_2)}{3 m_{3, 1} - m_2}$, 
which includes the case $ m_1 = m_2 = m_3 $ and if $ \theta = \pi/4 $ then 
$ m_{1, 3} = \dfrac{m_2 (m_{3, 1} + m_2)}{m_{3, 1} - m_2} $, which includes the case 
$ m_{1, 3} \to \infty $, $ m_2 = m_{3, 1}$.

It is useful to use the polar coordinates $ \rho $ ($ 0 < \rho < \infty $) and  
$ \alpha_i $ ($ 0 < \alpha_1 \le \theta $), defined by  
$ x_i = \rho\sin\alpha_i $, $ y_i = \rho \cos \alpha_i $. 
As follows from~(\ref{initial_system}), the wave function $ \Psi $ satisfies 
\begin{subequations}
\label{initial_system1}
\begin{equation}\label{initial_system1a}
\left[\dfrac{\partial^2}{\partial \rho^2 } +
\dfrac{1}{\rho}\dfrac{\partial}{\partial \rho }+
\dfrac{1}{\rho^2}\dfrac{\partial^2}{\partial \alpha^2 }- 
\varkappa^2 \right] \Psi = 0 ,
\end{equation}
\begin{equation}\label{initial_system1b}
\lim_{\alpha \rightarrow +0} \left(\frac{\partial}
{\partial\alpha } +\rho\lambda_1 \right)\Psi = 0,
\end{equation}
\begin{equation}\label{initial_system1c}
\lim_{\alpha \rightarrow \theta-0} \left(\frac{\partial}
{\partial\alpha } -\rho\lambda_2 \right)\Psi = 0. 
\end{equation}
\end{subequations}

As mentioned in introduction the problem with the zero-range potential 
for impenetrable particles is equivalent to diffraction problems 
of electromagnetic and acoustic waves on the impedance wedge. 
It is due to the equivalence of the boundary conditions~(\ref{bc2body}) 
and the impedance conditions 
\begin{equation}
\displaystyle
\lim_{z\rightarrow +0} \left[ \dfrac{\partial }{\partial 
\overrightarrow{n}_i} + i k \sin \gamma_i \right] \Psi = 0 \ , \quad i = 1, 2 , 
\end{equation}
where $ \overrightarrow{n}_i $ is the outer normal to the wedge surface. 

\section{Bound-state solutions}
%\subsection{Bound-state diffractionless solution}

Let us construct the diffraction less solution of the $ N $th bound state as 
a sum of $ 2 N + 1 $ exponentially decaying plane waves, 
\begin{equation}
\label{psiN0}
\Psi_N = \displaystyle \sum_{k = -N}^{N} 
A_k \exp{\left \{\displaystyle - \varkappa_N \rho 
\cos\left(\alpha - \beta_k \right) \right\} } \ . 
\end{equation}
The directions of plane waves determined by $ \beta_k $ are chosen to satisfy 
the mirror conditions with respect to the sector boundaries both at $ \alpha = 0 $ and 
$ \alpha = \theta $, namely, $ \beta_k = (-1)^{k + N} \gamma_1 - \tilde\beta_k $, 
$ \tilde\beta_k = (-1)^{k + N} \left[ \dfrac{k + N + 1}{2} \right] 2 \theta $
and the notation $ [ x ] $ means the entire part of $ x $. 

To satisfy the boundary conditions of~(\ref{initial_system1b}) at 
$ \alpha \to 0 $, one combines the $ k $th and ($ k + 1 $)th terms for $ k = -N + 2 j + 1 $ 
($ j = 0, 1,..., N - 1 $), which gives the recurrent relations for coefficients $A_k$, and use 
$ \lambda_1 = \kappa\sin\gamma_1 $ for the coefficient $A_{-N}$. 
To satisfy the boundary conditions of~(\ref{initial_system1c}) 
at $ \alpha \to \theta $ one combine the $ k $th and ($ k + 1 $)th terms for $ k= -N + 2 j $ 
($ j = 0, 1, ..., N - 1 $), which gives the remaining recurrent relations 
for coefficients $A_k$ and the condition on $A_N$. 
As a result, one obtains the recurrent relations for coefficients 
\begin{eqnarray} 
\label{A2k0}
\dfrac{A_{k+1}}{A_{k}} = \left\{
\begin{array}{l}\displaystyle
 \ \dfrac{\sin((k+N+1)\theta-\gamma_1)-\sin\gamma_1}
 {\sin((k+N+1)\theta-\gamma_1)+\sin\gamma_1}\ ,\quad k=-N+2j+1\\
 \\
 \ \dfrac{\sin((k+N+1)\theta-\gamma_1)-\sin\gamma_2}
 {\sin((k+N+1)\theta-\gamma_1)+\sin\gamma_2}\ ,\quad k=-N+2j
\end{array}
\right.
\end{eqnarray}
where $ j = 0, 1,..., N - 1 $ and the condition 
\begin{equation}
\label{gam1gam2}
\gamma_1 + \gamma_2 = (2N + 1) \theta 
\end{equation} 
for determination of the bound-state energy. 
From Eq.~(\ref{gam1gam2}) one obtains the expression for energy via the interaction strengths 
$\lambda_i$ and the kinematic angle $\theta$,  
\begin{equation}\label{kappan}
E_N (\lambda_1,\lambda_2,\theta) = -\varkappa_N^2 = 
-\dfrac{\lambda_1^2 + \lambda_2^2 + 2\lambda_1 \lambda_2\cos (2N+1) \theta}
{\sin^2 (2N+1) \theta}.
\end{equation}
Note that the bound state for $ \{ \lambda_1, \lambda_2, \theta \} $ gives 
the same energy $ E_N $ as the virtual state for 
$\{\lambda_1, -\lambda_2, \pi-\theta\}$,~i.~e., 
$ E_N (\lambda_1, \lambda_2, \theta ) = E_N (\lambda_1, -\lambda_2, \pi - \theta ) $.

The wave function in terms of the initial variables 
$\{ \lambda_1,\lambda_2,\theta\}$ takes the form 
\begin{eqnarray}\label{psiN}
\Psi_N = \displaystyle \sum_{k = -N}^{N} 
 A_k \exp{\left\{-\displaystyle\dfrac{\rho\left( \lambda_1
 \cos (\alpha+\tilde\beta_k-(2N+1)\theta) + \lambda_2 
 \cos(\alpha+\tilde\beta_k)\right)}{\sin (2N+1)\theta}
 	\right\}} \ , 
\end{eqnarray}
and $ 2 N $ coefficients $ A_k $ are determined by the recurrence relations as 
\begin{eqnarray}\label{A2k}
\dfrac{A_{k+1}}{A_{k}} = \left\{
\begin{array}{l}\displaystyle 
 \dfrac{\lambda_1\sin \dfrac{k-3N-1}{2}\,\theta + 
        \lambda_2 \sin \dfrac{k+N+1}{2}\,\theta}
 {-\lambda_1\cos \dfrac{k-3N-1}{2}\,\theta + 
   \lambda_2 \cos\dfrac{k+N+1}{2}\,\theta} 
 \ \cot \dfrac{k+N+1}{2}\,\theta\ ,\quad k=-N+2j+1\\
 \\
  \dfrac{\lambda_1\cos \dfrac{k-N}{2}\,\theta + 
         \lambda_2 \cos \dfrac{k+3N+2}{2}\,\theta}
 {-\lambda_1\sin \dfrac{k-N}{2}\,\theta + 
   \lambda_2 \sin\dfrac{k+3N+2}{2}\,\theta} 
 \ \tan \dfrac{k-N}{2}\,\theta\ ,\quad\quad\quad\quad\quad k=-N+2j
\end{array}
\right.
\end{eqnarray}
where $j = 0,1,...,N-1$, and the last coefficient is determined by 
normalization condition. 

%\subsubsection{Particular cases}

In the particular case $ N = 0 $, the ground-state energy is $ E_0 = -\varkappa_0^2 $ 
is obtained from the condition~(\ref{gam1gam2}) or~(\ref{kappan})  
that leads to 
\begin{eqnarray}
\varkappa_0 = \dfrac{
\sqrt{\lambda_1^2 + \lambda_2^2 + 2\lambda_1 \lambda_2	\cos  \theta}
}{\sin \theta}\ .
\end{eqnarray}
The normalized ground-state wave function is given by   
\begin{eqnarray}
\Psi_0(\rho,\alpha) = 2\varkappa_0 
\sqrt{\dfrac{\cos(\theta-\gamma_1)\cos\gamma_1}{\sin\theta}}
\displaystyle \exp{\left\{-\displaystyle \varkappa_0 \rho 
  \cos(\alpha - \gamma_1)\right\}}\ ,
\end{eqnarray}
where $\gamma_1 = \arcsin\dfrac{\lambda_1}{\varkappa_0} $. 
The alternative form is 
\begin{eqnarray}\nonumber
\Psi_0(\rho,\alpha) = 
2 \sqrt{\dfrac{(\lambda_1^2 + \lambda_2^2)\cos\theta + 
   \lambda_1\lambda_2 (1 + \cos^2\theta) }{\sin^3\theta}}
\exp{\left\{-\displaystyle \dfrac{\rho\{ \lambda_1 
  \cos (\alpha-\theta) + \lambda_2 \cos\alpha\}}{\sin\theta}
 \right\}} \ . 
\end{eqnarray}

Analogously, for the first excited-state ($ N = 1 $) the binding energy is
$ E_1 = -\varkappa_1^2 $, where  
\begin{eqnarray} 
\nonumber
\varkappa_1 = \dfrac{\sqrt{\lambda_1^2 + \lambda_2^2 + 
2 \lambda_1 \lambda_2 \cos  3\theta}}{\sin 3\theta}\, .
\end{eqnarray}
The unnormalized excited-state wave function, as follows from~(\ref{psiN0}),~(\ref{A2k0}) 
is given by 
\begin{eqnarray}\nonumber
&& \displaystyle \Psi_1(\rho,\alpha) \sim \ 
\exp{\left\{-\displaystyle \varkappa_1 \rho 
\cos(\alpha -\gamma_1)\right\}}+
\tan(\theta-\gamma_1)\,  \cot(\gamma_1-2\theta) \ 
\exp{\left\{-\displaystyle \varkappa_1 \rho 
\cos(\alpha -\gamma_1 + 2\theta)\right\}} + \\
&& \quad\quad\quad \quad\quad  \tan\theta\,  \cot(\gamma_1-2\theta) \  
 \exp{\left\{-\displaystyle \varkappa_1 \rho 
\cos(\alpha +\gamma_1- 2\theta)\right\}} \ . 
\end{eqnarray} 
The alternative form is 
\begin{eqnarray}
\nonumber
&& \Psi_1(\rho,\alpha) \sim 
\exp{\left\{-\displaystyle\dfrac{\rho\left\{ \lambda_1\cos 
(\alpha-3\theta) + \lambda_2 \cos\alpha\right\}}{\sin 3\theta}
 \right\}}+
\dfrac{\lambda_1\cos\theta+\lambda_2\cos 2\theta}
{\lambda_1\sin\theta-\lambda_2\sin 2\theta}\cdot\\  \nonumber
&&  \quad \quad \quad \quad\left( \tan\theta\   
   \ \exp{\left\{-\displaystyle
  \dfrac{\rho \left\{ \lambda_1\cos (\alpha+\theta) + 
                      \lambda_2 \cos(\alpha-2\theta)\right\} 
  }{\sin 3\theta} \right\}}+\right.\\
&&  \quad\quad\left.\quad\quad
  \dfrac{-\lambda_1\sin2\theta+\lambda_2\sin \theta}
{\lambda_1\cos2\theta+\lambda_2\cos \theta} \ 
  \exp{\left\{-\displaystyle
  \dfrac{\rho\left\{ \lambda_1\cos (\alpha-\theta) + 
                     \lambda_2 \cos(\alpha+2\theta)\right\}}
  {\sin 3\theta}
    \right\}}  
 \right) .
 \end{eqnarray}
 
\subsection{Arising of bound states}

\begin{figure*}[th!] 
\vspace{-.6cm}
\hspace{-1.5cm}
\includegraphics[width=0.72\textwidth]{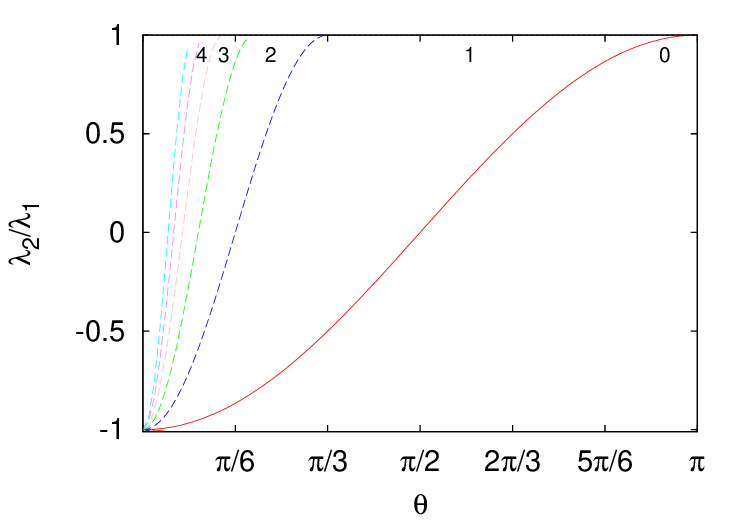}	
%{lam_phi1d-eps-converted-to.pdf}
\hspace{.3cm}
\vspace{-.6cm}
{\caption{The number of the bound states $N$ for different 
values of kinematic angle $\theta$ and ratio of the strengths of 
interactions $\lambda_2/\lambda_1$ for positive $\lambda_1$ and  
$\lambda_1\ge\lambda_2$.} 
		\label{fig_en}} 
	\vspace{-.5cm}
\end{figure*}

Without loss of generality one consider the positive values of $\lambda_1$
satisfying $\lambda_1\ge\lambda_2$.
Therefore, the lowest threshold is $-\lambda_1^2$ and the binding energy is 
equal to $\epsilon_B=min(\epsilon_2)-E_N = -\lambda_1^2-E_N$ reads as
\begin{equation}\label{epsilonn}
\epsilon_B = \left(\dfrac{\lambda_2 + \lambda_1\cos (2N+1) \theta}
{\sin (2N+1)\theta}\right)^2.
\end{equation}
The mass ratios, at which a bound states for fixed $\theta$ and 
$\lambda_2/\lambda_1$ appear, can be found from conditions 
$\epsilon_B=0$, where $\epsilon_B$ is taken from Eq.~(\ref{epsilonn}). 
As a result, the line $\lambda_2/\lambda_1=-\cos(2N+1)\theta$ on the 
$\lambda_2/\lambda_1$ - $\theta$ plane separates areas with $N$ and 
$N+1$ states. 
The phase diagram shows the number of the bound states on a plane of 
parameters $\theta$ and $\lambda_2/\lambda_1$ is presented 
in Fig.~\ref{fig_en}. 
Above the line $ \lambda_2/\lambda_1 = -\cos(2N + 1) \theta $ there is a bound 
$ (N + 1) $th state with decreasing for large $\rho$ wave function and below 
it there is a virtual state with negative $ \varkappa $ that leads to 
the growing wave function for large distances $ \rho $ for some $ \alpha $.

The ($ N + 1 $)th bound state exist for $ \theta < \dfrac{\pi}{2 N + 1} $ in the case 
$ \lambda_1 = \lambda_2 $ and for $ \theta < \dfrac{\pi}{2 (2 N + 1)} $ in the case 
$ \lambda_1 = 0 $. 

%\subsection{Symmetrical solutions for $\lambda_1=\lambda_2$}

%\subsection{Discussion of bound-state energy of McGuire}

%\subsection{Connection with Malyuzhinets's analytical solution of 
%the scattering problem}

%\section{Conclusion}

\bibliographystyle{unsrt}
\bibliography{diff,onedim2}

\end{document}